\documentclass[aps,prd,onecolumn,nofootinbib,superscriptaddress,floatfix,longbibliography]{revtex4-2}

\usepackage{amsmath,amssymb}
\usepackage{slashed}
\usepackage{bm}
\usepackage{graphicx}
\usepackage[hidelinks]{hyperref}
\usepackage{color}
\usepackage{comment}

\allowdisplaybreaks
\begin{document}

\title{Exclusive charged-pion production in neutrino scattering as a probe of gluon GTMDs}

\author{Shuo Lin}
\affiliation{Key Laboratory of Particle Physics and Particle Irradiation (MOE), Institute of Frontier and
Interdisciplinary Science, Shandong University, Qingdao, Shandong 266237, China}
\author{Duxin Zheng}
\email{duxin.zheng@iat.cn}
\affiliation{Particle Physics Research Center,
Shandong Institute of Advanced Technology, Jinan 250103, China}

\date[]{}

\begin{abstract}
We investigate gluon generalized transverse-momentum-dependent
distributions (GTMDs) in the hard exclusive charged-current process
$\nu p\to \ell^-\pi^+p'$. Focusing on the gluon channel, we derive the weak-boson helicity amplitudes for both longitudinal and transverse polarizations within the framework of collinear twist-three factorization. The resulting amplitudes
are expressed in terms of gluon GTMDs and their transverse-momentum moments.
Of particular interest are $F^g_{1,4}$ and $G^g_{1,1}$, whose appropriate
moments are related to gluon canonical
orbital angular momentum and gluon spin-orbit correlations, respectively. We further obtain the azimuthal decomposition of the differential cross section for fixed proton helicities, including interference between different weak-boson helicity states.
The GTMD combinations
containing $F^g_{1,4}$ and $G^g_{1,1}$ enter both quadratically in the purely
transverse contributions and linearly through longitudinal--transverse
interference. Our results highlight the potential of exclusive neutrino pion production for probing gluon GTMDs through polarization and azimuthal observables.
\end{abstract}

\maketitle

\section{Introduction}
\label{sec:introduction}
Hard-scattering processes probe different aspects of nucleon structure. Inclusive deep-inelastic scattering constrains collinear parton distribution functions (PDFs), whereas semi-inclusive deep-inelastic scattering and Drell--Yan production provide access to transverse-momentum-dependent distributions (TMDs) \cite{Collins:1989gx,Mulders:1995dh,Bacchetta:2006tn}. Hard exclusive reactions probe generalized parton distributions (GPDs), which retain the momentum transfer to the target. Their Fourier transforms at zero skewness provide transverse spatial information, while their moments are related to nucleon form factors and angular momentum \cite{Muller:1994ses,Ji:1996ek,Radyushkin:1996ru,Burkardt:2000za,Ji:1996nm,Diehl:2003ny,Belitsky:2005qn,Radyushkin:2000uy,Liuti:2026jid,Guo:2026swz}.

Generalized transverse-momentum-dependent distributions (GTMDs) provide a
more differential description by retaining both the average parton transverse momentum $\boldsymbol k_\perp$ and the transverse momentum transfer $\boldsymbol\Delta_\perp$ \cite{Meissner:2008ay,Meissner:2009ww}. The GTMD correlator can reduce to a GPD correlator after integration over $\boldsymbol k_\perp$ and to a TMD correlator in the forward limit
\cite{Meissner:2009ww,Kanazawa:2014nha}. At zero skewness, the Fourier transforms
of GTMDs with respect to the transverse momentum transfer give Wigner distributions \cite{Belitsky:2003nz,Lorce:2011kd,Lorce:2011ni,Lorce:2013pza}, the quantum-mechanical analogue of classical phase-space distributions.
Of particular interest are the gluon
GTMDs $F^g_{1,4}$ and $G^g_{1,1}$, which have no direct GPD or TMD
counterparts. The transverse moments of
these functions in the zero-skewness forward limit are related to gluon
canonical orbital angular momentum and gluon spin-orbit correlations,
respectively
\cite{Jaffe:1989jz,Hatta:2011ku,Hatta:2012cs,Kanazawa:2014nha,Lorce:2014mxa,Bhattacharya:2024sck}.

Hard exclusive meson production has long been studied as a probe of GPDs \cite{Mankiewicz:1997uy,Frankfurt:1999fp,Goloskokov:2009ia}. Collinear factorization has been established at leading power for meson electroproduction by longitudinal virtual photons \cite{Collins:1996fb}, and higher-order
QCD corrections have been calculated within this
framework~\cite{Belitsky:2001nq,Muller:2013jur,Chen:2026vff}. More recently, exclusive pion and heavy-meson production have been explored as probes of GTMDs through azimuthal observables \cite{Bhattacharya:2023yvo,Bhattacharya:2023hbq,Bhattacharya:2026qnd}. Other proposed processes for accessing GTMDs include exclusive double Drell--Yan and double-quarkonium production, as well as diffractive dijet production \cite{Bhattacharya:2017bvs,Echevarria:2022ztg,Bhattacharya:2018lgm,Boussarie:2018zwg,Hatta:2016dxp,Ji:2016jgn,
Hatta:2016aoc,Bhattacharya:2022vvo,Tan:2024dmz,Boer:2021upt,Boer:2023mip}. The electron--ion collider programs provide an experimental setting for
these complementary lepton--hadron probes
\cite{AbdulKhalek:2021gbh,Anderle:2021wcy}. 

Charged-current neutrino scattering provides an alternative probe of nucleon structure, with helicity structures distinct from those in electromagnetic processes. Early studies investigated neutrino-induced exclusive meson production within the GPD framework \cite{Kopeliovich:2012dr,Kopeliovich:2014pea,Lehmann-Dronke:2001pec}. Subsequent work emphasized the importance of gluon GPD contributions \cite{Pire:2017tvv}, followed by a more detailed phenomenological analysis \cite{Chen:2024adg}. In addition, NLO QCD corrections to deeply virtual pion and kaon
production in neutrino scattering were studied in
Ref.~\cite{Siddikov:2016zmt}. These observations motivate extending the neutrino
production framework beyond the collinear GPD limit and examining the
transverse-momentum dependence of the off-forward gluon correlator.

In this work, we investigate the hard exclusive charged-current process
\begin{align}
\nu(l)+p(p,\lambda)
\longrightarrow
\ell^-(l')+\pi^+(l_\pi)+p'(p',\lambda').
\label{eq:process}
\end{align}
We focus on the two-gluon contribution on the proton side and retain the
transverse-momentum dependence of the off-forward matrix element $
\langle p',\lambda'|
F^{+i}F^{+j}
|p,\lambda\rangle .
$ The pion is described by its leading-twist two-particle distribution
amplitude. 

At tree level, we perform a collinear expansion of the hard-scattering
kernel through first order in $\boldsymbol k_\perp$ and
$\boldsymbol\Delta_\perp$
\cite{Ellis:1982wd,Ellis:1982cd}. We derive the helicity amplitudes for both
longitudinally and transversely polarized weak bosons. The
longitudinal nonflip amplitude contains the leading collinear contribution
and provides a benchmark against the established gluon-GPD result. The transverse helicity amplitudes arise at kinematic twist-three order and are power suppressed relative to the leading longitudinal amplitudes. We then derive the azimuthal decomposition of the differential cross section for fixed proton helicities, including contributions from different weak-boson helicity states and their interference. The compact expressions in the main text use an angle-independent
approximation for the scalar GTMDs; the corresponding angle-dependent
transverse amplitudes are given in Appendix~\ref{app:angular_complete}.

The resulting amplitudes involve several distinct combinations of gluon GTMDs. The differential cross section exhibits characteristic azimuthal modulations, including $\cos\phi$, $\sin\phi$, and $\cos2\phi$ terms for an unpolarized proton target, as well as proton-helicity-dependent $\sin2\phi$ terms. Notably, the parity-violating charged-current interaction allows a $\sin\phi$ modulation to survive proton-helicity averaging. In particular, the combinations containing $F^g_{1,4}$ and $G^g_{1,1}$ enter linearly through longitudinal--transverse interference and quadratically through transverse-amplitude products. These observables provide complementary sensitivity to gluon orbital angular momentum and spin--orbit correlations.

The remainder of the paper is organized as follows.
Section~\ref{sec:kinematics_gtmd} introduces the kinematics, the gluon GTMD
correlator, and the pion distribution amplitude.
Section~\ref{sec:hard} presents the reduced convolutions and helicity
amplitudes. Section~\ref{sec:cross_sections} derives the azimuthal
decomposition and the associated cross-section terms. A summary of the results is given in
Section~\ref{sec:conclusion}.

\section{Kinematics and nonperturbative inputs}
\label{sec:kinematics_gtmd}

\subsection{Kinematics and conventions}
\label{sec:kinematics}

We consider the hard exclusive charged-current process defined in
Eq.~\eqref{eq:process}. The momentum transferred by the weak current is
\begin{align}
q=l-l',
\end{align}
and the standard leptoproduction variables are
\begin{align}
Q^2&=-q^2,
&
s&=(l+p)^2,
&
t&=\Delta^2,
&
\Delta&=p'-p,
\nonumber\\
P&=\frac{p+p'}{2},
&
x_B&=\frac{Q^2}{2p\cdot q},
&
y&=\frac{p\cdot q}{p\cdot l},
&
W^2&=(p+q)^2 .
\label{eq:basic_variables}
\end{align}
They satisfy
\begin{align}
W^2=M^2+Q^2\left(\frac{1}{x_B}-1\right),
\label{eq:W2_relation}
\end{align}
where $M$ denotes the proton mass. We use the light-front convention
\begin{align}
v^\pm=\frac{v^0\pm v^3}{\sqrt{2}},
\qquad
v^\mu=[v^+,v^-,\boldsymbol v_\perp],
\label{eq:light_cone}
\end{align}
for which
\begin{align}
v^2=2v^+v^--\boldsymbol v_\perp^2.
\end{align}

The skewness parameter is defined as
\begin{align}
\xi
&=-\frac{\Delta^+}{2P^+}
=-\frac{p'^+-p^+}{p'^++p^+}.
\label{eq:xi_def}
\end{align}
We work in a symmetric frame with $\boldsymbol P_\perp=0$, in which the
initial and final proton momenta are parametrized as
\begin{align}
p^\mu
&=
\left[
(1+\xi)P^+,
\frac{M^2+\boldsymbol\Delta_\perp^2/4}
{2(1+\xi)P^+},
-\frac{\boldsymbol\Delta_\perp}{2}
\right],
\nonumber\\
p'^\mu
&=
\left[
(1-\xi)P^+,
\frac{M^2+\boldsymbol\Delta_\perp^2/4}
{2(1-\xi)P^+},
\frac{\boldsymbol\Delta_\perp}{2}
\right].
\label{eq:symmetric_proton_momenta}
\end{align}
It follows that
\begin{align}
t
&=
-\frac{\boldsymbol\Delta_\perp^2+4\xi^2M^2}
{1-\xi^2},
\label{eq:t_xi_relation}
\\
t_0
&=
-\frac{4\xi^2M^2}{1-\xi^2},
\qquad
\boldsymbol\Delta_\perp^2
=
(1-\xi^2)(t_0-t).
\label{eq:t0_relation}
\end{align}
When $|t| \ll Q^2$ and nucleon-mass corrections are neglected,
the skewness parameter is given by
\begin{align}
\xi
\simeq
\frac{x_B}{2-x_B}
.
\label{eq:xi_xB_relation}
\end{align}

For the two-gluon contribution, the partonic subprocess is
\begin{align}
W^+(q)+g(k_1)
\longrightarrow
\pi^+(l_\pi)+g(k_2).
\label{eq:hard_subprocess}
\end{align}
The average gluon momentum is defined by
\begin{align}
k=\frac{k_1+k_2}{2},
\qquad
k^+=xP^+,
\label{eq:average_gluon_momentum}
\end{align}
and momentum conservation gives
\begin{align}
k_1=k-\frac{\Delta}{2},
\qquad
k_2=k+\frac{\Delta}{2},
\qquad
q+k_1=l_\pi+k_2.
\label{eq:gluon_momenta_exact}
\end{align}
In the hard-scattering approximation used below, the small minus components
of the gluon momenta are neglected, while the transverse components are
retained to the order required by the collinear expansion:
\begin{align}
k_1^\mu
&\simeq
\left[
(x+\xi)P^+,
0,
\boldsymbol k_\perp-\frac{\boldsymbol\Delta_\perp}{2}
\right],
\nonumber\\
k_2^\mu
&\simeq
\left[
(x-\xi)P^+,
0,
\boldsymbol k_\perp+\frac{\boldsymbol\Delta_\perp}{2}
\right].
\label{eq:gluon_momenta_approx}
\end{align}

\begin{figure}[t]
  \centering
  \includegraphics[width=0.6\linewidth]{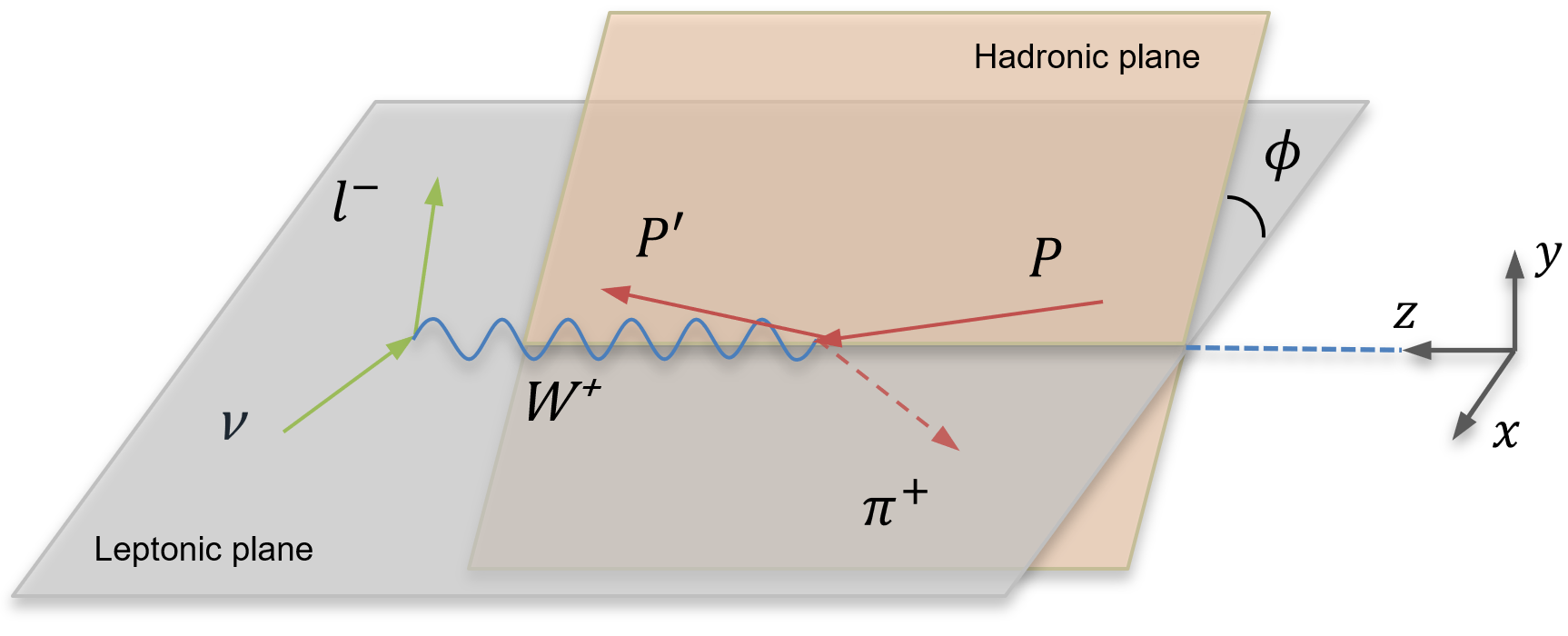}
  \caption{Kinematics of exclusive charged-pion production,
  $\nu(l)+p(p)\to\ell^-(l')+\pi^+(l_\pi)+p'(p')$.
  The exchanged $W^+$ carries momentum $q=l-l'$.
  The azimuthal angle $\phi$ is measured from
  $\boldsymbol{\Delta}_\perp$ to $\boldsymbol{l}_\perp$.}
  \label{fig:charged_pion_kinematics}
\end{figure}

For the azimuthal decomposition, we choose a frame with
$\boldsymbol q_\perp=0$ and orient the hadronic plane such that
\begin{align}
\boldsymbol\Delta_\perp
&=
\left(
|\boldsymbol\Delta_\perp|,
0
\right),
\nonumber\\
\boldsymbol l_\perp
=
\boldsymbol l'_\perp
&=
|\boldsymbol l_\perp|
\left(
\cos\phi,
\sin\phi
\right).
\label{eq:azimuthal_convention}
\end{align}
The angle \(\phi\) is the azimuthal angle between the leptonic and hadronic planes, as shown in
Fig.~\ref{fig:charged_pion_kinematics}.

\subsection{Gluon GTMD correlator}
\label{sec:gtmd}

The gluon GTMD correlator is defined at equal light-front time,
$z^+=0$. With $z^\mu=[0,z^-,\boldsymbol z_\perp]$, we use
\begin{align}
W_{\lambda'\lambda}^{g[ij]}
\left(
x,\boldsymbol k_\perp,\Delta
\right)
&=
\frac{1}{P^+}
\int
\frac{dz^-d^2\boldsymbol z_\perp}{(2\pi)^3}
e^{ixP^+z^--i\boldsymbol k_\perp\cdot\boldsymbol z_\perp}
\nonumber\\
&\quad\times
\left\langle
p',\lambda'
\left|
F_a^{+i}\left(-\frac{z}{2}\right)
{\cal U}_{ab}^{[{\cal C}]}
\left[-\frac{z}{2},\frac{z}{2}\right]
F_b^{+j}\left(\frac{z}{2}\right)
\right|
p,\lambda
\right\rangle .
\label{eq:gluon_gtmd_correlator}
\end{align}
Here $i,j=1,2$ are transverse indices and
${\cal U}^{[{\cal C}]}$ denotes a gauge connector in the adjoint
representation along a contour ${\cal C}$. 

We define the transverse tensors by
\begin{align}
\delta_\perp^{ij}
&=\delta^{ij},
&
\epsilon_\perp^{12}
&=-\epsilon_\perp^{21}=1,
&
\boldsymbol a_\perp\times\boldsymbol b_\perp
&=
\epsilon_\perp^{ij}a_\perp^i b_\perp^j.
\label{eq:transverse_tensors}
\end{align}
The trace and antisymmetric projections of the gluon correlator are
\begin{align}
W_{\lambda'\lambda}^{g}
&=
\delta_\perp^{ij}
W_{\lambda'\lambda}^{g[ij]},
\label{eq:unpolarized_gluon_projection}
\\
\widetilde W_{\lambda'\lambda}^{g}
&=
-i\epsilon_\perp^{ij}
W_{\lambda'\lambda}^{g[ij]}.
\label{eq:polarized_gluon_projection}
\end{align}
The leading-twist gluon correlator is parametrized by 16 independent GTMDs \cite{Lorce:2013pza}. We consider its trace and antisymmetric projections
\begin{align}
W_{\lambda'\lambda}^{g}
&=
\frac{1}{2M}
\bar u(p',\lambda')
\Bigg[
F_{1,1}^{g}
+
\frac{i\sigma^{i+}k_\perp^i}{P^+}F_{1,2}^{g}
+
\frac{i\sigma^{i+}\Delta_\perp^i}{P^+}F_{1,3}^{g}
+
\frac{i\sigma^{ij}k_\perp^i\Delta_\perp^j}{M^2}
F_{1,4}^{g}
\Bigg]
u(p,\lambda),
\label{eq:Wg_projection}
\end{align}
and
\begin{align}
\widetilde W_{\lambda'\lambda}^{g}
&=
\frac{1}{2M}
\bar u(p',\lambda')
\Bigg[
-\frac{
i\boldsymbol k_\perp\times\boldsymbol\Delta_\perp
}{M^2}
G_{1,1}^{g}
+
\frac{i\sigma^{i+}\gamma_5}{P^+}
\left(
k_\perp^iG_{1,2}^{g}
+
\Delta_\perp^iG_{1,3}^{g}
\right)
+
i\sigma^{+-}\gamma_5G_{1,4}^{g}
\Bigg]
u(p,\lambda).
\label{eq:Wg_tilde_projection}
\end{align}
The scalar GTMDs depend on
\begin{align}
F_{1,n}^{g},G_{1,n}^{g}
=
F_{1,n}^{g}\left(
x,\xi, 
\boldsymbol k_\perp^2,
\boldsymbol k_\perp\cdot\boldsymbol\Delta_\perp,
\boldsymbol\Delta_\perp^2
\right),G_{1,n}^{g}
\left(
x,\xi, 
\boldsymbol k_\perp^2,
\boldsymbol k_\perp\cdot\boldsymbol\Delta_\perp,
\boldsymbol\Delta_\perp^2
\right),
\label{eq:gtmd_arguments}
\end{align}

Integration over the average gluon transverse momentum gives the
corresponding gluon GPD correlators. In the normalization adopted here,
\begin{align}
\int d^2\boldsymbol k_\perp\,
W_{\lambda'\lambda}^{g}
&=
\frac{1}{2P^+}
\bar u(p',\lambda')
\left[
H^g(x,\xi,t)\gamma^+
+
E^g(x,\xi,t)
\frac{i\sigma^{+\alpha}\Delta_\alpha}{2M}
\right]
u(p,\lambda),
\label{eq:gtmd_to_gpd_unpolarized}
\end{align}
and
\begin{align}
\int d^2\boldsymbol k_\perp\,
\widetilde W_{\lambda'\lambda}^{g}
&=
\frac{1}{2P^+}
\bar u(p',\lambda')
\left[
\widetilde H^g(x,\xi,t)\gamma^+\gamma_5
+
\widetilde E^g(x,\xi,t)
\frac{\gamma_5\Delta^+}{2M}
\right]
u(p,\lambda).
\label{eq:gtmd_to_gpd_polarized}
\end{align}
Individual transverse moments of the scalar GTMDs generally enter these
relations in linear combinations. A single $F_{1,n}^{g}$ or
$G_{1,n}^{g}$ should therefore not, in general, be identified with a single
gluon GPD. With the present normalization, the forward limits are
\begin{align}
H^g(x,0,0)
&=
xg(x),
&
\widetilde H^g(x,0,0)
&=
x\Delta g(x).
\label{eq:gluon_gpd_forward_limits}
\end{align}
In the forward limit $\xi\to0$ and
$\boldsymbol\Delta_\perp\to0$, the GTMD correlator reduces to the
corresponding gluon TMD correlator. At $\xi=0$, a Fourier transform with
respect to $\boldsymbol\Delta_\perp$ gives a gluon Wigner distribution in
transverse phase space
\cite{Meissner:2009ww,Lorce:2013pza}.

The canonical gluon orbital angular momentum (OAM) distribution
$L_{\mathrm{can}}^g(x)$ and the gluon spin--orbit correlation
distribution $C^g(x)$ are given by transverse-momentum moments
at $\xi=0$ and $\boldsymbol{\Delta}_\perp=0$~\cite{Hatta:2016aoc,Bhattacharya:2024sck,Hatta:2024otc},
\begin{align}
xL_{\mathrm{can}}^g(x)
&=
-\int d^2\boldsymbol k_\perp\,
\frac{\boldsymbol k_\perp^2}{M^2}
F_{1,4}^{g}
\left(
x,0,
\boldsymbol k_\perp^2,
0,
0
\right),
\label{eq:F14_oam_relation}
\\
xC^g(x)
&=
\int d^2\boldsymbol k_\perp\,
\frac{\boldsymbol k_\perp^2}{M^2}
G_{1,1}^{g}
\left(
x,0,
\boldsymbol k_\perp^2,
0,
0
\right).
\label{eq:G11_spin_orbit_relation}
\end{align}
The canonical OAM interpretation assumes light-front staple-shaped gauge
links~\cite{Hatta:2016aoc}. The
integrated canonical gluon OAM is
\begin{align}
L_{\mathrm{can}}^g
=
\int_0^1 dx\,L_{\mathrm{can}}^g(x).
\label{eq:integrated_gluon_oam}
\end{align}

\subsection{Leading-twist pion distribution amplitude}
\label{sec:pion_da}
The leading-twist pion distribution amplitude is defined through the vacuum-to-pion matrix element of a gauge-invariant bilocal axial-vector operator on the light cone
\begin{align}
&\left\langle
0
\left|
\bar d\left(-\frac{\tau}{2}\right)
\gamma^\mu\gamma_5
{\cal U}\left[-\frac{\tau}{2},\frac{\tau}{2}\right]
u\left(\frac{\tau}{2}\right)
\right|
\pi^+(l_\pi)
\right\rangle
\nonumber\\
&\qquad=
if_\pi l_\pi^\mu
\int_0^1dz\,
e^{-i(2z-1)l_\pi\cdot\tau/2}
\phi_\pi(z),
\label{eq:pion_da_definition}
\end{align}
where ${\cal U}$ denotes a straight lightlike Wilson line 
\cite{Lepage:1980fj,Efremov:1979qk,Pire:2017tvv}.

With the Dirac and fundamental-color indices written explicitly, the
corresponding leading-twist momentum-space projector reads
\begin{align}
{\cal P}_{\pi,\alpha\beta}^{ij}(z)
&=
\frac{if_\pi}{4N_c}
\delta^{ij}
\left(
\gamma_5\slashed l_\pi
\right)_{\alpha\beta}
\phi_\pi(z),
\label{eq:pion_projector}
\end{align}

The pion distribution amplitude is normalized according to
\begin{align}
\int_0^1 dz\,\phi_\pi(z)=1.
\label{eq:pion_da_norm}
\end{align}
In the isospin-symmetric limit, $m_u=m_d$, it satisfies
\begin{align}
\phi_\pi(z)
=
\phi_\pi(1-z).
\label{eq:pion_da_symmetry}
\end{align}
This symmetry eliminates contributions that are antisymmetric under
$z\leftrightarrow1-z$ and will be used below to simplify the reduced
hard-scattering convolutions.
Higher-twist pion contributions have been studied in exclusive meson electroproduction \cite{Goloskokov:2011rd,Duplancic:2023xrt}.

\section{Hard convolutions and helicity amplitudes}
\label{sec:hard}

\begin{figure}[t]
  \centering
\includegraphics[width=0.6\linewidth]{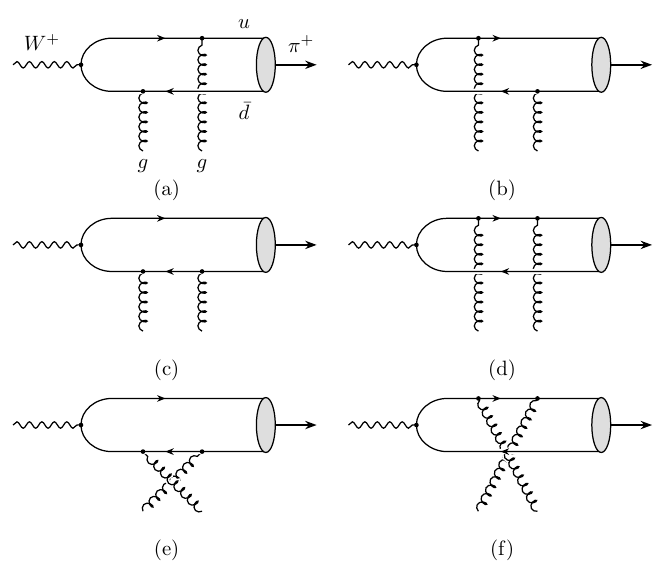}
  \caption{Six tree-level diagrams for the two-gluon hard subprocess
  $W^+(q)+g(k_1)\to\pi^+(l_\pi)+g(k_2)$.
  The shaded ellipse represents the projection of the outgoing
  $u\bar d$ pair onto the pion distribution amplitude.
  Particle labels are shown in panel~(a).}
  \label{fig:two_gluon_diagrams}
\end{figure}

At tree level, the two-gluon contribution to the hadronic charged-current
amplitude is organized as
\begin{align}
{\cal M}^{\mu}_{\lambda'\lambda}
&=
\int_0^1 dz\,\phi_\pi(z)
\int_{-1}^{1}dx
\int d^2\boldsymbol k_\perp\,
W^{g[ij]}_{\lambda'\lambda}
\left(
x,\boldsymbol k_\perp,\Delta
\right)
\nonumber\\
&\quad\times
{ H}^{\mu}_{ij}
\left(
x,\xi,z,
\boldsymbol k_\perp,
\boldsymbol\Delta_\perp
\right),
\label{eq:master_amplitude}
\end{align}
where $H^\mu_{ij}$ is the hard-scattering kernel obtained from
the Feynman diagrams shown in Fig.~\ref{fig:two_gluon_diagrams}.

Projecting onto the polarization vector $\varepsilon_\mu(q,\Lambda)$
of the virtual $W^+$, we define the helicity amplitudes as
\begin{align}
{\cal M}_{0\lambda',\Lambda\lambda}
&=\varepsilon_\mu(q,\Lambda){\cal M}^{\mu}_{\lambda'\lambda},
\qquad \Lambda=+,-,0.
\label{eq:helicity_amplitude_definition}
\end{align}
The labels $\Lambda=\pm$ denote the two transverse polarizations,
and $\Lambda=0$ denotes the longitudinal polarization.
The first index is fixed at zero because the pion has spin zero.
The initial- and final-state proton helicities are $\lambda/2$
and $\lambda'/2$, respectively, with $\lambda,\lambda'=\pm1$.
A tilde denotes a proton-helicity-flip amplitude.
Keeping the transverse polarization vector explicit, we obtain
\begin{align}
{\cal M}^T
&={\cal C}\delta_{\lambda\lambda'}\Bigg[
\frac{\boldsymbol\varepsilon_\perp\times\boldsymbol\Delta_\perp}{Q^2}
\Big({\cal F}_{1,1a}^T+\lambda({\cal F}_{1,4}^T+{\cal G}_{1,4}^T)\Big)
-\frac{\boldsymbol\varepsilon_\perp\cdot\boldsymbol\Delta_\perp}{Q^2}
({\cal F}_{1,1b}^T+{\cal G}_{1,1}^T)\Bigg],
\nonumber\\
{\cal M}^L
&={\cal C}\delta_{\lambda\lambda'}\frac{{\cal F}_{1,1}^L}{Q},
\nonumber\\
\tilde{\cal M}^T
&={\cal C}\delta_{\lambda,-\lambda'}
\frac{M(\boldsymbol\varepsilon_\perp\times\boldsymbol S_\perp)}{Q^2}
(\widetilde{\cal F}_{1,2}^T+\widetilde{\cal G}_{1,2}^T),
\nonumber\\
\tilde{\cal M}^L
&={\cal C}\delta_{\lambda,-\lambda'}
\frac{\boldsymbol\Delta_\perp\times\boldsymbol S_\perp}{QM}
(\widetilde{\cal F}_{1,1}^L+\widetilde{\cal F}_{1,3}^L).
 \label{amplitude}
\end{align}
The common normalization is
\begin{align}
{\cal C}
&=
\frac{if_\pi e g_s^2}{8N_c\sin\theta_W}
V_{ud}.
\label{eq:normalization_C}
\end{align}
Here all bold transverse products are Euclidean, and $\boldsymbol S_\perp=(-i,\lambda)$. The reduced GTMD convolutions $\cal F, \cal G,\widetilde{\cal F},\widetilde{\cal G}$ appearing here are defined below. For compactness, we introduce
\begin{align}
{\cal D}_\xi(x)
&=
\left(x-\xi+i\epsilon\right)
\left(x+\xi-i\epsilon\right),
\label{eq:Dxi_definition}\\
{\cal D}_\xi^2(x)
&=
\left(x-\xi+i\epsilon\right)^2
\left(x+\xi-i\epsilon\right)^2,
\qquad
\epsilon\to0^+.
\label{eq:Dxi_squared}
\end{align}
The simple and squared pole structures arise from the field-strength
matching and from the transverse-momentum expansion of the hard kernel.

To obtain compact analytic amplitudes in the main text, we now make an
angular-independence approximation for every scalar GTMD entering the
convolution,
\begin{equation}
 f(x,\xi,\boldsymbol k_\perp^2,
 \boldsymbol k_\perp\!\cdot\boldsymbol\Delta_\perp,
 \boldsymbol\Delta_\perp^2)
 \;\longrightarrow\;
 f_{\rm iso}(x,\xi,\boldsymbol k_\perp^2,
 \boldsymbol\Delta_\perp^2).
 \label{eq:isotropic_GTMD_assumption}
\end{equation}
This is a model truncation, not a consequence of transverse rotational
covariance or of QCD symmetry. It implies
\begin{align}
 \int d^2\boldsymbol k_\perp\,k_\perp^i f_{\rm iso}&=0,
 &
 \int d^2\boldsymbol k_\perp\,k_\perp^i k_\perp^j f_{\rm iso}
 &=\frac{\delta_\perp^{ij}}{2}
 \int d^2\boldsymbol k_\perp\,\boldsymbol k_\perp^2 f_{\rm iso}.
 \label{eq:isotropic_angular_average}
\end{align}

Appendix~\ref{app:angular_complete}
removes this assumption, derives the directed and quadrupole moments, and gives
the corresponding transverse amplitudes. In the remainder of the main text
we use $f^{(0)}=\int d^2\boldsymbol k_\perp f_{\rm iso}$ and
$f^{(1)}=\int d^2\boldsymbol k_\perp
\boldsymbol k_\perp^2 f_{\rm iso}/M^2$.
The arguments $(x,\xi,\boldsymbol\Delta_\perp)$ of these moments, as well
as the superscript $g$ on the underlying scalar GTMDs, are suppressed in the
following expressions. After contracting the hard kernel with the GTMD
correlator, the reduced convolutions are
\begin{align}
{\cal F}^{T}_{1,1a}
&=
\int_{-1}^{1}dx
\int_0^1dz\,
\phi_\pi(z)
\frac{
i(2z-1)
}{
2\sqrt{2}\sqrt{1-\xi^2}\,
z^2(1-z)^2\,
{\cal D}_\xi(x)
}
F^{(0)}_{1,1},
\label{eq:F11Ta}\\
{\cal F}^{T}_{1,1b}
&=
\int_{-1}^{1}dx
\int_0^1dz\,
\phi_\pi(z)
\frac{
\xi^2\left(6z^2-6z+1\right)
-x^2(1-2z)^2
}{
2\sqrt{2}\sqrt{1-\xi^2}\,
z^2(1-z)^2\,
{\cal D}_\xi^2(x)
}
F^{(0)}_{1,1},
\label{eq:F11Tb}\\
{\cal F}^{L}_{1,1}
&=
-\int_{-1}^{1}dx
\int_0^1dz\,
\phi_\pi(z)
\frac{
\sqrt{2}
}{
\sqrt{1-\xi^2}\,
z(1-z)\,
{\cal D}_\xi(x)
}
F^{(0)}_{1,1},
\label{eq:F11L}\\
\widetilde{\cal F}^{L}_{1,1}
&=
\int_{-1}^{1}dx
\int_0^1dz\,
\phi_\pi(z)
\frac{
1
}{
\sqrt{2}\sqrt{1-\xi^2}\,
z(1-z)\,
{\cal D}_\xi(x)
}
F^{(0)}_{1,1},
\label{eq:Ftilde11L}\\
{\cal G}^{T}_{1,1}
&=
\int_{-1}^{1}dx
\int_0^1dz\,
\phi_\pi(z)
\frac{
\sqrt{2}\xi^2
}{
\sqrt{1-\xi^2}z(1-z)\,
{\cal D}_\xi^2(x)
}
G^{(1)}_{1,1},
\label{eq:G11T}\\
\widetilde{\cal F}^{T}_{1,2}
&=
\int_{-1}^{1}dx
\int_0^1dz\,
\phi_\pi(z)
\frac{
\xi x\sqrt{1-\xi^2}
}{
\sqrt{2}\,
z(1-z)\,
{\cal D}_\xi^2(x)
}
F^{(1)}_{1,2},
\label{eq:Ftilde12T}\\
\widetilde{\cal G}^{T}_{1,2}
&=
-\int_{-1}^{1}dx
\int_0^1dz\,
\phi_\pi(z)
\frac{
\sqrt{2}\xi^2\sqrt{1-\xi^2}
}{
z(1-z)\,
{\cal D}_\xi^2(x)
}
G^{(1)}_{1,2},
\label{eq:Gtilde12T}\\
\widetilde{\cal F}^{L}_{1,3}
&=
-\int_{-1}^{1}dx
\int_0^1dz\,
\phi_\pi(z)
\frac{
\sqrt{2}\sqrt{1-\xi^2}
}{
z(1-z)\,
{\cal D}_\xi(x)
}
F^{(0)}_{1,3},
\label{eq:Ftilde13L}\\
{\cal F}^{T}_{1,4}
&=
i\int_{-1}^{1}dx
\int_0^1dz\,
\phi_\pi(z)
\frac{
\xi x
}{
\sqrt{2}\,
\sqrt{1-\xi^2}z(1-z)\,
{\cal D}_\xi^2(x)
}
F^{(1)}_{1,4},
\label{eq:F14T}\\
{\cal G}^{T}_{1,4}
&=
i\int_{-1}^{1}dx
\int_0^1dz\,
\phi_\pi(z)
\frac{
\sqrt{2}\xi x
}{
\sqrt{1-\xi^2}\,
z(1-z)\,
{\cal D}_\xi^2(x)
}
G^{(0)}_{1,4}.
\label{eq:G14T}
\end{align}
The superscripts $L$ and $T$ identify the weak-boson polarization associated
with a reduced convolution. A tilde on a reduced convolution labels its
occurrence in the proton-helicity-flip sector. Some transverse convolutions develop pion-endpoint singularities in the
strict collinear approximation and require a prescription for numerical
evaluation. In earlier pion-production studies, these were treated
phenomenologically by a cutoff motivated by pion-quark transverse momentum
\cite{Bhattacharya:2023hbq}, or by retaining that transverse momentum in
propagator denominators together with Sudakov suppression
\cite{Goloskokov:2009ia,Goloskokov:2011rd}.

For the helicity amplitudes, we use the Breit frame
\begin{align}
    q^\mu=\left[-\frac{Q}{\sqrt{2}},\frac{Q}{\sqrt{2}},0,0\right],
\end{align}
and the weak-boson polarization vectors
\begin{align}
  \varepsilon^\mu(q,0)&=\frac{1}{\sqrt{2}}[1,1,0,0],\nonumber\\
  \varepsilon^\mu(q,+)&=\frac{1}{\sqrt{2}}[0,0,-1,i],\nonumber\\
  \varepsilon^\mu(q,-)&=\frac{1}{\sqrt{2}}[0,0,1,i].
\end{align}

The proton-helicity-nonflip amplitudes are
\begin{align}
{\cal M}_{0\lambda',+\lambda}
&=
{\cal C}\,
\delta_{\lambda\lambda'}
\frac{|\boldsymbol\Delta_\perp|}
{\sqrt{2}Q^2}
\Bigg[
-i{\cal F}^{T}_{1,1a}
+{\cal F}^{T}_{1,1b}
+{\cal G}^{T}_{1,1}
-i\lambda
\left(
{\cal F}^{T}_{1,4}
+{\cal G}^{T}_{1,4}
\right)
\Bigg],
\label{eq:Mplus_nonflip}\\
{\cal M}_{0\lambda',-\lambda}
&=
{\cal C}\,
\delta_{\lambda\lambda'}
\frac{|\boldsymbol\Delta_\perp|}
{\sqrt{2}Q^2}
\Bigg[
-i{\cal F}^{T}_{1,1a}
-{\cal F}^{T}_{1,1b}
-{\cal G}^{T}_{1,1}
-i\lambda
\left(
{\cal F}^{T}_{1,4}
+{\cal G}^{T}_{1,4}
\right)
\Bigg],
\label{eq:Mminus_nonflip}\\
{\cal M}_{0\lambda',0\lambda}
&=
{\cal C}\,
\delta_{\lambda\lambda'}
\frac{1}{Q}
{\cal F}^{L}_{1,1}.
\label{eq:Mzero_nonflip}
\end{align}
The proton-helicity-flip amplitudes are
\begin{align}
\widetilde{\cal M}_{0\lambda',+\lambda}
&=
-{\cal C}\,
\delta_{\lambda,-\lambda'}
\frac{(1+\lambda)M}
{\sqrt{2}Q^2}
\left(
\widetilde{\cal F}^{T}_{1,2}
+\widetilde{\cal G}^{T}_{1,2}
\right),
\label{eq:Mplus_flip}\\
\widetilde{\cal M}_{0\lambda',-\lambda}
&=
-{\cal C}\,
\delta_{\lambda,-\lambda'}
\frac{(1-\lambda)M}
{\sqrt{2}Q^2}
\left(
\widetilde{\cal F}^{T}_{1,2}
+\widetilde{\cal G}^{T}_{1,2}
\right),
\label{eq:Mminus_flip}\\
\widetilde{\cal M}_{0\lambda',0\lambda}
&=
{\cal C}\,
\delta_{\lambda,-\lambda'}
\frac{\lambda|\boldsymbol\Delta_\perp|}
{QM}
\left(
\widetilde{\cal F}^{L}_{1,1}
+\widetilde{\cal F}^{L}_{1,3}
\right).
\label{eq:Mzero_flip}
\end{align}

The transverse nonflip amplitudes contain several distinct helicity
structures. The contribution ${\cal F}^{T}_{1,1a}$ enters with the same sign
for $\Lambda=+$ and $\Lambda=-$, whereas
${\cal F}^{T}_{1,1b}+{\cal G}^{T}_{1,1}$ changes sign under
$\Lambda\to-\Lambda$. The combination
${\cal F}^{T}_{1,4}+{\cal G}^{T}_{1,4}$ is correlated with the initial
proton helicity through the factor $\lambda$. In the flip sector, the
factors $1\pm\lambda$ select the allowed transverse helicity transitions.

For a symmetric leading-twist pion distribution amplitude, the kernel
defining ${\cal F}^{T}_{1,1a}$ is antisymmetric under
$z\leftrightarrow1-z$. Hence,
\begin{align}
{\cal F}^{T}_{1,1a}=0
\label{eq:F11Ta_zero}
\end{align}
in the isospin-symmetric approximation. We retain this term in
Eqs.~\eqref{eq:Mplus_nonflip} and \eqref{eq:Mminus_nonflip} to display the
amplitude before imposing the pion-DA symmetry.

The longitudinal nonflip amplitude scales as $1/Q$. The transverse nonflip
and flip amplitudes scale as
$|\boldsymbol\Delta_\perp|/Q^2$ and $M/Q^2$, respectively, and are
suppressed by one hadronic transverse scale relative to the leading
longitudinal contribution. The longitudinal flip amplitude has the same
nominal hard-scale behavior as the longitudinal nonflip amplitude but
vanishes at zero transverse momentum transfer owing to its explicit factor
$|\boldsymbol\Delta_\perp|/M$. The longitudinal nonflip result provides the
connection to the collinear gluon-GPD result of
Ref.~\cite{Pire:2017tvv}, whereas the transverse amplitudes retain
transverse-momentum moments that are absent in the strictly collinear
treatment.

\section{Angular decomposition of the differential cross section}
\label{sec:cross_sections}

Neglecting the charged-lepton mass, the differential cross section for fixed
initial- and final-state proton helicities is decomposed as
\begin{align}
\frac{d^4\sigma_{\lambda'\lambda}}
{dy\,dQ^2\,dt\,d\phi}
&=
\frac{\alpha_{\mathrm{em}}}{4\pi^2}
\frac{Q^2}
{y\sin^2\theta_W\left(Q^2+M_W^2\right)^2}
\left(
1-y+\frac{y^2}{2}
\right)
\nonumber\\
&\quad\times
\Bigg[
\frac{d\sigma_{T_1}}{dt}
+
\varepsilon\frac{d\sigma_L}{dt}
-
\sqrt{2\varepsilon(1+\varepsilon)}
\cos\phi\,
\frac{d\sigma_{LT_1}}{dt}
+
\varepsilon\cos2\phi\,
\frac{d\sigma_{TT}}{dt}
\nonumber\\
&\qquad
+
\sqrt{2\varepsilon(1-\varepsilon)}
\sin\phi\,
\frac{d\sigma_{LT'_1}}{dt}
+
\sqrt{1-\varepsilon^2}\,
\frac{d\sigma_{T_2}}{dt}
\nonumber\\
&\qquad
-
\sqrt{2\varepsilon(1-\varepsilon)}
\cos\phi\,
\frac{d\sigma_{LT_2}}{dt}
-
\sqrt{2\varepsilon(1+\varepsilon)}
\sin\phi\,
\frac{d\sigma_{LT'_2}}{dt}
\nonumber\\
&\qquad
+
\varepsilon\sin2\phi\,
\frac{d\sigma_{TT'}}{dt}
\Bigg],
\label{eq:differential_cross_section}
\end{align}
where $M_W$ is the $W$-boson mass and
\begin{align}
\varepsilon
&=
\frac{1-y}{1-y+y^2/2}.
\label{eq:epsilon}
\end{align}
We label the nine helicity-response functions by
$T_1,T_2,L,LT_1,LT_2,LT'_1,LT'_2,TT$, and $TT'$, following the
response-function organization of Ref.~\cite{Sobczyk:2018ghy}.
The two $LT$ responses multiply $\cos\phi$, the two $LT'$ responses
multiply $\sin\phi$, and $TT'$ multiplies $\sin2\phi$. For related lepton-scattering conventions, see
Ref.~\cite{Diehl:2005pc}.

For fixed proton helicities, the total weak-boson helicity amplitude is
defined as
\begin{align}
{\cal A}_{\Lambda;\lambda'\lambda}
&=
{\cal M}_{0\lambda',\Lambda\lambda}
+
\widetilde{\cal M}_{0\lambda',\Lambda\lambda},
\qquad
\Lambda=+,-,0.
\label{eq:total_helicity_amplitude}
\end{align}
Here ${\cal M}$ and $\widetilde{\cal M}$ denote the
proton-helicity-nonflip and proton-helicity-flip amplitudes, respectively.
Since they are proportional to $\delta_{\lambda\lambda'}$ and
$\delta_{\lambda,-\lambda'}$, they have support in mutually exclusive
proton-helicity channels and do not interfere for fixed $\lambda$ and
$\lambda'$.

We use the shorthand
\begin{align}
\Delta_T
&=
\left|\boldsymbol\Delta_\perp\right|.
\label{eq:DeltaT_definition}
\end{align}
Inserting the amplitudes of Sec.~\ref{sec:hard} and using
${\cal F}_{1,1a}^{T}=0$, the quantities entering
Eq.~\eqref{eq:differential_cross_section} are
\begin{align}
\frac{d\sigma_{T_1}}{dt}
&=
\frac{x_B^2}{32\pi Q^4}
\left(
\left|{\cal A}_{+;\lambda'\lambda}\right|^2
+
\left|{\cal A}_{-;\lambda'\lambda}\right|^2
\right)
\nonumber\\*
&=
\frac{x_B^2}{32\pi Q^4}
\left|{\cal C}\right|^2
\Bigg\{
\delta_{\lambda\lambda'}
\frac{\Delta_T^2}{Q^4}
\Bigg[
\left|
{\cal F}^{T}_{1,1b}
+
{\cal G}^{T}_{1,1}
\right|^2
+
\left|
{\cal F}^{T}_{1,4}
+
{\cal G}^{T}_{1,4}
\right|^2
\Bigg]
\nonumber\\*
&\hspace{2.0cm}
+
2\delta_{\lambda,-\lambda'}
\frac{M^2}{Q^4}
\left|
\widetilde{\cal F}^{T}_{1,2}
+
\widetilde{\cal G}^{T}_{1,2}
\right|^2
\Bigg\},
\label{eq:sigmaT}
\\[1.2ex]
\frac{d\sigma_L}{dt}
&=
\frac{x_B^2}{16\pi Q^4}
\left|{\cal A}_{0;\lambda'\lambda}\right|^2
\nonumber\\*
&=
\frac{x_B^2}{16\pi Q^4}
\left|{\cal C}\right|^2
\Bigg\{
\delta_{\lambda\lambda'}
\frac{1}{Q^2}
\left|
{\cal F}^{L}_{1,1}
\right|^2
+
\delta_{\lambda,-\lambda'}
\frac{\Delta_T^2}{Q^2M^2}
\left|
\widetilde{\cal F}^{L}_{1,1}
+
\widetilde{\cal F}^{L}_{1,3}
\right|^2
\Bigg\},
\label{eq:sigmaL}
\\[1.2ex]
\frac{d\sigma_{LT_1}}{dt}
&=
\frac{\sqrt{2}x_B^2}{32\pi Q^4}
\operatorname{Re}
\left[
{\cal A}_{0;\lambda'\lambda}^{*}
\left(
{\cal A}_{+;\lambda'\lambda}
-
{\cal A}_{-;\lambda'\lambda}
\right)
\right]
\nonumber\\*
&=
\frac{x_B^2}{16\pi Q^7}
\left|{\cal C}\right|^2
\Delta_T
\Bigg\{
\delta_{\lambda\lambda'}
\operatorname{Re}
\left[
\left({\cal F}^{L}_{1,1}\right)^*
\left(
{\cal F}^{T}_{1,1b}
+
{\cal G}^{T}_{1,1}
\right)
\right]
\nonumber\\*
&\hspace{2.0cm}
-
\delta_{\lambda,-\lambda'}
\operatorname{Re}
\left[
\left(
\widetilde{\cal F}^{L}_{1,1}
+
\widetilde{\cal F}^{L}_{1,3}
\right)^*
\left(
\widetilde{\cal F}^{T}_{1,2}
+
\widetilde{\cal G}^{T}_{1,2}
\right)
\right]
\Bigg\},
\label{eq:sigmaLT}
\\[1.2ex]
\frac{d\sigma_{TT}}{dt}
&=
-\frac{x_B^2}{16\pi Q^4}
\operatorname{Re}
\left[
{\cal A}_{+;\lambda'\lambda}
{\cal A}_{-;\lambda'\lambda}^{*}
\right]
\nonumber\\*
&=
\frac{x_B^2}{32\pi Q^8}
\left|{\cal C}\right|^2
\delta_{\lambda\lambda'}
\Delta_T^2
\Bigg[
\left|
{\cal F}^{T}_{1,1b}
+
{\cal G}^{T}_{1,1}
\right|^2
-
\left|
{\cal F}^{T}_{1,4}
+
{\cal G}^{T}_{1,4}
\right|^2
\Bigg],
\label{eq:sigmaTT}
\\[1.2ex]
\frac{d\sigma_{LT'_1}}{dt}
&=
\frac{\sqrt{2}x_B^2}{32\pi Q^4}
\operatorname{Im}
\left[
{\cal A}_{0;\lambda'\lambda}^{*}
\left(
{\cal A}_{-;\lambda'\lambda}
-
{\cal A}_{+;\lambda'\lambda}
\right)
\right]
\nonumber\\*
&=
\frac{x_B^2}{16\pi Q^7}
\left|{\cal C}\right|^2
\Delta_T
\Bigg\{
-\delta_{\lambda\lambda'}
\operatorname{Im}
\left[
\left({\cal F}^{L}_{1,1}\right)^*
\left(
{\cal F}^{T}_{1,1b}
+
{\cal G}^{T}_{1,1}
\right)
\right]
\nonumber\\*
&\hspace{2.0cm}
+
\delta_{\lambda,-\lambda'}
\operatorname{Im}
\left[
\left(
\widetilde{\cal F}^{L}_{1,1}
+
\widetilde{\cal F}^{L}_{1,3}
\right)^*
\left(
\widetilde{\cal F}^{T}_{1,2}
+
\widetilde{\cal G}^{T}_{1,2}
\right)
\right]
\Bigg\},
\label{eq:sigmasinphi}
\\[1.2ex]
\frac{d\sigma_{T_2}}{dt}
&=
\frac{x_B^2}{32\pi Q^4}
\left(
-\left|{\cal A}_{+;\lambda'\lambda}\right|^2
+\left|{\cal A}_{-;\lambda'\lambda}\right|^2
\right)
\nonumber\\*
&=
-\lambda
\frac{x_B^2}{16\pi Q^8}
\left|{\cal C}\right|^2
\Bigg\{
\delta_{\lambda\lambda'}
\Delta_T^2
\operatorname{Im}
\left[
\left(
{\cal F}^{T}_{1,1b}
+
{\cal G}^{T}_{1,1}
\right)^*
\left(
{\cal F}^{T}_{1,4}
+
{\cal G}^{T}_{1,4}
\right)
\right]
\nonumber\\*
&\hspace{2.0cm}
+
\delta_{\lambda,-\lambda'}
M^2
\left|
\widetilde{\cal F}^{T}_{1,2}
+
\widetilde{\cal G}^{T}_{1,2}
\right|^2
\Bigg\},
\label{eq:sigmaT_PV}
\\[1.2ex]
\frac{d\sigma_{LT_2}}{dt}
&=
-\frac{\sqrt{2}x_B^2}{32\pi Q^4}
\operatorname{Re}
\left[
{\cal A}_{0;\lambda'\lambda}^{*}
\left(
{\cal A}_{+;\lambda'\lambda}
+
{\cal A}_{-;\lambda'\lambda}
\right)
\right]
\nonumber\\*
&=
\lambda
\frac{x_B^2}{16\pi Q^7}
\left|{\cal C}\right|^2
\Delta_T
\Bigg\{
-\delta_{\lambda\lambda'}
\operatorname{Im}
\left[
\left({\cal F}^{L}_{1,1}\right)^*
\left(
{\cal F}^{T}_{1,4}
+
{\cal G}^{T}_{1,4}
\right)
\right]
\nonumber\\*
&\hspace{2.0cm}
+
\delta_{\lambda,-\lambda'}
\operatorname{Re}
\left[
\left(
\widetilde{\cal F}^{L}_{1,1}
+
\widetilde{\cal F}^{L}_{1,3}
\right)^*
\left(
\widetilde{\cal F}^{T}_{1,2}
+
\widetilde{\cal G}^{T}_{1,2}
\right)
\right]
\Bigg\},
\label{eq:sigmacosphi_PV}
\\[1.2ex]
\frac{d\sigma_{LT'_2}}{dt}
&=
-\frac{\sqrt{2}x_B^2}{32\pi Q^4}
\operatorname{Im}
\left[
{\cal A}_{0;\lambda'\lambda}^{*}
\left(
{\cal A}_{+;\lambda'\lambda}
+
{\cal A}_{-;\lambda'\lambda}
\right)
\right]
\nonumber\\*
&=
\lambda
\frac{x_B^2}{16\pi Q^7}
\left|{\cal C}\right|^2
\Delta_T
\Bigg\{
\delta_{\lambda\lambda'}
\operatorname{Re}
\left[
\left({\cal F}^{L}_{1,1}\right)^*
\left(
{\cal F}^{T}_{1,4}
+
{\cal G}^{T}_{1,4}
\right)
\right]
\nonumber\\*
&\hspace{2.0cm}
+
\delta_{\lambda,-\lambda'}
\operatorname{Im}
\left[
\left(
\widetilde{\cal F}^{L}_{1,1}
+
\widetilde{\cal F}^{L}_{1,3}
\right)^*
\left(
\widetilde{\cal F}^{T}_{1,2}
+
\widetilde{\cal G}^{T}_{1,2}
\right)
\right]
\Bigg\},
\label{eq:sigmasinphi_PV}
\\[1.2ex]
\frac{d\sigma_{TT'}}{dt}
&=
\frac{x_B^2}{16\pi Q^4}
\operatorname{Im}
\left[
{\cal A}_{+;\lambda'\lambda}
{\cal A}_{-;\lambda'\lambda}^{*}
\right]
\nonumber\\*
&=
\lambda
\frac{x_B^2}{16\pi Q^8}
\left|{\cal C}\right|^2
\delta_{\lambda\lambda'}
\Delta_T^2
\operatorname{Re}
\left[
\left(
{\cal F}^{T}_{1,1b}
+
{\cal G}^{T}_{1,1}
\right)^*
\left(
{\cal F}^{T}_{1,4}
+
{\cal G}^{T}_{1,4}
\right)
\right].
\label{eq:sigmasin2phi}
\end{align}

The spin-orbit-related GTMD $G_{1,1}^g$ enters through the combination
${\cal F}^{T}_{1,1b}+{\cal G}^{T}_{1,1}$, whereas the
orbital-angular-momentum-related GTMD $F_{1,4}^g$ enters through
${\cal F}^{T}_{1,4}+{\cal G}^{T}_{1,4}$. 

The two combinations enter the angular terms in complementary ways. The
combination containing ${\cal G}^{T}_{1,1}$ appears linearly through its
interference with the longitudinal amplitudes in $d\sigma_{LT_1}/dt$ and
$d\sigma_{LT'_1}/dt$. The combination containing
${\cal F}^{T}_{1,4}$ appears linearly in
$d\sigma_{LT_2}/dt$ and
$d\sigma_{LT'_2}/dt$. The purely transverse terms contain
quadratic or bilinear products of these combinations:
$d\sigma_{T_1}/dt$ and $d\sigma_{TT}/dt$ contain their absolute squares, whereas
$d\sigma_{T_2}/dt$ and $d\sigma_{TT'}/dt$ contain the
imaginary and real parts, respectively, of their mutual interference.
Measurements of several angular dependences would therefore provide
complementary information on the magnitudes and relative phases of the
reduced GTMD combinations. In the collinear gluon-GPD limit at $\Delta_\perp=0$, our
spin-averaged result for longitudinal $W$ exchange reproduces
the pure-gluon contribution in Ref.~\cite{Pire:2017tvv}. An important feature of the charged-current channel is that
it allows for a contribution from color-singlet
two-gluon exchange, which is forbidden by charge conjugation
symmetry in exclusive $\pi^0$ electroproduction via single-photon
exchange, thus offering a distinct avenue for probing the
gluon structure of the nucleon.

\section{Conclusion}
\label{sec:conclusion}

We have investigated the tree-level two-gluon contribution to the hard exclusive charged-current process
\begin{align}
\nu p \to \ell^- \pi^+ p',
\end{align}
within a gluon GTMD framework. We perform a collinear expansion of the hard-scattering kernel to kinematic twist-three accuracy, with the pion described by its leading-twist distribution amplitude. We derive the proton-helicity-conserving and helicity-flip amplitudes for longitudinally and transversely polarized weak bosons and obtain the corresponding azimuthal decomposition of the differential cross section. The leading longitudinal helicity-nonflip amplitude is consistent with the collinear gluon-GPD result, whereas the transverse amplitudes involve transverse-momentum moments of gluon GTMDs.

The resulting cross section exhibits distinct azimuthal modulations arising from interference between different weak-boson helicity states. In particular, the combinations involving the gluon GTMDs $F^g_{1,4}$ and $G^g_{1,1}$ enter linearly through different longitudinal--transverse interference terms, giving rise to distinct $\cos\phi$ and $\sin\phi$ terms. We find that the proton-helicity-independent $\cos2\phi$ and proton-helicity-dependent $\sin2\phi$ modulations, which arise from interference between kinematic twist-three transverse amplitudes, are sensitive to specific transverse-momentum moments of the gluon GTMDs $F^g_{1,4}$ and $G^g_{1,1}$. These angular structures are sensitive to both the magnitudes and relative phases of the corresponding GTMD combinations. Notably, after averaging over proton helicities, a $\sin\phi$ modulation associated with the imaginary part of longitudinal--transverse interference can survive due to the parity-violating charged-current interaction. These results illustrate the potential of polarization and azimuthal observables for probing gluon orbital angular momentum and spin--orbit correlations.

Looking ahead, several important extensions of the present work merit further investigation. These include quark-channel contributions, as well as a more complete treatment of pion-side transverse-momentum effects and endpoint singularities, which will be important for a more comprehensive and quantitatively precise description of the process.

%%%%%%%%%%%%%%%%%%%%
\begin{acknowledgements} 
 This work has been supported by the National Natural Science Foundation of China under Grant No. 12505102~(D.~Z.) and the Shandong
Province Natural Science Foundation under Grant No. ZR2024QA104~(D.~Z.).
\end{acknowledgements}
%%%%%%%%%%%%%%%%%%%%

\appendix
\section{Angle-dependent transverse convolution at nonzero transfer}
\label{app:angular_complete}

This appendix removes the angular-independence assumption in
Eq.~\eqref{eq:isotropic_GTMD_assumption} while retaining the same
first-order hard-kernel expansion as in the main text.

\subsection{Directed and rank-two moments}

Angular correlations in gluon phase space have also been studied in the
small-$x$ regime \cite{Hagiwara:2016kam,Zhou:2016rnt}.
For a scalar GTMD
$f=f(x,\xi,\boldsymbol k_\perp^2,
\boldsymbol k_\perp\!\cdot\boldsymbol\Delta_\perp,
\boldsymbol\Delta_\perp^2)$, define
$\widehat\Delta_\perp^i=\Delta_\perp^i/
|\boldsymbol\Delta_\perp|$ and introduce the moments
\begin{align}
 f^{[0]}&\equiv\int d^2\boldsymbol k_\perp\,f,
 &
 f^{[D]}&\equiv\int d^2\boldsymbol k_\perp\,
 \frac{\boldsymbol k_\perp\!\cdot\boldsymbol\Delta_\perp}
 {\boldsymbol\Delta_\perp^2}\,f,
 \label{eq:app_moments_0D}\\
 f^{[R]}&\equiv\int d^2\boldsymbol k_\perp\,
 \frac{\boldsymbol k_\perp^2}{M^2}\,f,
 &
 f^{[L]}&\equiv\int d^2\boldsymbol k_\perp\,
 \frac{(\boldsymbol k_\perp\!\cdot
 \widehat{\boldsymbol\Delta}_\perp)^2}{M^2}\,f,
 \label{eq:app_moments_RL}\\
 f^{[Q]}&\equiv 2f^{[L]}-f^{[R]},
 &
 f^{[\perp]}&\equiv f^{[R]}-f^{[Q]}
 =2\left(f^{[R]}-f^{[L]}\right).
 \label{eq:app_moments_Qperp}
\end{align}
Two-dimensional rotational covariance gives
\begin{align}
 \int d^2\boldsymbol k_\perp\,k_\perp^i f
 &=\Delta_\perp^i f^{[D]},
 \label{eq:app_rank_one}\\
 \frac{1}{M^2}\int d^2\boldsymbol k_\perp\,
 k_\perp^i k_\perp^j f
 &=\frac{\delta_\perp^{ij}}{2}f^{[R]}
 +\left(\widehat\Delta_\perp^i\widehat\Delta_\perp^j
 -\frac{\delta_\perp^{ij}}{2}\right)f^{[Q]}.
 \label{eq:app_rank_two}
\end{align}
The first identity follows because no transverse vector other than
$\Delta_\perp^i$ is available after integration. Taking the trace and the
$\widehat\Delta_\perp^i\widehat\Delta_\perp^j$ projection of the most general
symmetric rank-two tensor fixes the two coefficients in
Eq.~\eqref{eq:app_rank_two}. Consequently, for arbitrary $a_\perp$ and
$b_\perp$,
\begin{align}
 \int d^2\boldsymbol k_\perp\,(a_\perp\!\cdot k_\perp)f
 &=(a_\perp\!\cdot\Delta_\perp)f^{[D]},
 \label{eq:app_directed_contraction}\\
 \frac{2}{M^2}\int d^2\boldsymbol k_\perp\,
 (a_\perp\!\cdot k_\perp)(b_\perp\!\cdot k_\perp)f
 &=(a_\perp\!\cdot b_\perp)f^{[R]}
 +\left[2(a_\perp\!\cdot\widehat\Delta_\perp)
 (b_\perp\!\cdot\widehat\Delta_\perp)
 -a_\perp\!\cdot b_\perp\right]f^{[Q]},
 \label{eq:app_rank_two_contraction}\\
 \frac{1}{M^2}\int d^2\boldsymbol k_\perp\,
 (a_\perp\!\cdot k_\perp)
 (\boldsymbol k_\perp\!\times\boldsymbol\Delta_\perp)f
 &=\frac12(a_\perp\!\times\boldsymbol\Delta_\perp)f^{[\perp]},
 \label{eq:app_dot_cross}\\
 \frac{1}{M^2}\int d^2\boldsymbol k_\perp\,
 (a_\perp\!\times k_\perp)
 (\boldsymbol k_\perp\!\times\boldsymbol\Delta_\perp)f
 &=-\frac12(a_\perp\!\cdot\boldsymbol\Delta_\perp)f^{[\perp]}.
 \label{eq:app_cross_cross}
\end{align}
These tensor identities retain the polar-angle dependence of the scalar
GTMD inside the angular integral. Replacing it by an angle-independent
radial function is justified only after imposing
Eq.~\eqref{eq:isotropic_GTMD_assumption}.

\subsection{Complete angular integration within the expanded hard kernel}

All bold transverse products below are two-dimensional Euclidean products,
with the cross product defined in Eq.~\eqref{eq:transverse_tensors}. The
unbolded four-dimensional transverse product used in the intermediate hard
trace obeys
\begin{equation}
 (a_\perp\!\cdot b_\perp)_{\rm four-dimensional}
 =-(\boldsymbol a_\perp\!\cdot\boldsymbol b_\perp)_{\rm Euclidean}.
 \label{eq:app_metric_map}
\end{equation}

We use $\boldsymbol S_\perp=(-i,\lambda)$ below. Direct contraction of the hard trace with Eqs.~\eqref{eq:app_rank_one} and
\eqref{eq:app_rank_two} gives
\begin{align}
 {\cal H}_{F_{1,1}}^T
 &=\frac{e g_s^2\delta_{\lambda\lambda'}}
 {2\sin\theta_W\sqrt{1-\xi^2}}
 \nonumber\\*
 &\quad\times\Bigg\{
 \frac{2\sqrt2\,\xi x
 (\boldsymbol\varepsilon_\perp\!\cdot\boldsymbol\Delta_\perp)}
 {Q^2z(1-z){\cal D}_\xi(x)}F_{1,1}^{[D]}
 \nonumber\\*
 &\qquad+
 \Bigg[
 -\frac{\sqrt2[\xi^2(6z^2-6z+1)-x^2(1-2z)^2]
 (\boldsymbol\varepsilon_\perp\!\cdot\boldsymbol\Delta_\perp)}
 {2Q^2z^2(1-z)^2{\cal D}_\xi(x)}
 \nonumber\\*
 &\hspace{2.0cm}
 +\frac{i\sqrt2(2z-1)
 (\boldsymbol\varepsilon_\perp\!\times\boldsymbol\Delta_\perp)}
 {2Q^2z^2(1-z)^2}
 \Bigg]F_{1,1}^{[0]}\Bigg\},
 \label{eq:app_full_F11}
\\[1.2ex]
 {\cal H}_{F_{1,2}}^T
 &=\frac{ e g_s^2\sqrt{1-\xi^2}}
 {2M\sin\theta_W}\delta_{\lambda,-\lambda'}
 \frac{2\sqrt2\,\xi xM^2}{Q^2z(1-z){\cal D}_\xi(x)}
 \nonumber\\*
 &\quad\times\left[
 \frac12(\boldsymbol\varepsilon_\perp\!\times\boldsymbol S_\perp)
 F_{1,2}^{[\perp]}
 +(\boldsymbol\varepsilon_\perp\!\cdot
 \widehat{\boldsymbol\Delta}_\perp)
 (\widehat{\boldsymbol\Delta}_\perp\!\times\boldsymbol S_\perp)
 F_{1,2}^{[Q]}\right],
 \label{eq:app_full_F12}
\\[1.2ex]
 {\cal H}_{F_{1,3}}^T
 &=0,
 \label{eq:app_full_F13}
\\[1.2ex]
 {\cal H}_{F_{1,4}}^T
 &=\frac{i e g_s^2\lambda\delta_{\lambda\lambda'}}
 {4\sin\theta_W\sqrt{1-\xi^2}}
 \frac{2\sqrt2\,\xi x
 (\boldsymbol\varepsilon_\perp\!\times\boldsymbol\Delta_\perp)}
 {Q^2z(1-z){\cal D}_\xi(x)}
 F_{1,4}^{[\perp]},
 \label{eq:app_full_F14}\\
 {\cal H}_{G_{1,1}}^T
 &=-\frac{ e g_s^2\delta_{\lambda\lambda'}}
 {4\sin\theta_W\sqrt{1-\xi^2}}
 \frac{4\sqrt2\,\xi^2
 (\boldsymbol\varepsilon_\perp\!\cdot\boldsymbol\Delta_\perp)}
 {Q^2z(1-z){\cal D}_\xi(x)}
 G_{1,1}^{[\perp]},
 \label{eq:app_full_G11}
\\[1.2ex]
 {\cal H}_{G_{1,2}}^T
 &=-\frac{ e g_s^2\sqrt{1-\xi^2}}
 {2M\sin\theta_W}\delta_{\lambda,-\lambda'}
 \frac{4\sqrt2\,\xi^2M^2}{Q^2z(1-z){\cal D}_\xi(x)}
 \nonumber\\*
 &\quad\times\left[
 \frac12(\boldsymbol\varepsilon_\perp\!\times\boldsymbol S_\perp)
 G_{1,2}^{[\perp]}
 +(\boldsymbol S_\perp\!\cdot\widehat{\boldsymbol\Delta}_\perp)
 (\boldsymbol\varepsilon_\perp\!\times
 \widehat{\boldsymbol\Delta}_\perp)G_{1,2}^{[Q]}
 \right],
 \label{eq:app_full_G12}
\\[1.2ex]
 {\cal H}_{G_{1,3}}^T
 &=0,
 \label{eq:app_full_G13}\\
 {\cal H}_{G_{1,4}}^T
 &=\frac{i e g_s^2\lambda\delta_{\lambda\lambda'}}
 {2\sin\theta_W\sqrt{1-\xi^2}}
 (\boldsymbol\varepsilon_\perp\!\times\boldsymbol\Delta_\perp)
 \nonumber\\*
 &\quad\times\left[
 \frac{4\sqrt2\,\xi^2}{Q^2z(1-z){\cal D}_\xi(x)}G_{1,4}^{[D]}
 +\frac{2\sqrt2\,\xi x}{Q^2z(1-z){\cal D}_\xi(x)}G_{1,4}^{[0]}
 \right].
 \label{eq:app_full_G14}
\end{align}

The common factor $1/2$ from the gluon-correlator contraction is included in
these subamplitudes. The fully folded transverse amplitude is
\begin{align}
 {\cal M}_{\lambda'\lambda}^{T}(\boldsymbol\varepsilon_\perp)
 &=\frac{i f_\pi}{8N_c}V_{ud}
\int_0^1dz\,\phi_\pi(z)\int_{-1}^{1}dx\,
 \frac{1}{{\cal D}_\xi(x)}
 \nonumber\\
 &\quad\times\sum_{X\in\{F_{1,1},F_{1,2},F_{1,3},F_{1,4},
 G_{1,1},G_{1,2},G_{1,3},G_{1,4}\}}{\cal H}_X^T(x,z).
 \label{eq:app_full_folded}
\end{align}
All partonic poles use the causal prescription of
Eq.~\eqref{eq:Dxi_definition}. Each factor $1/{\cal D}_\xi(x)$
in a subamplitude combines with the outer factor in
Eq.~\eqref{eq:app_full_folded} to give $1/{\cal D}_\xi^2(x)$;
terms without an additional factor retain a simple pole product.
The numerator polynomials in $x$ and $\xi$ are unchanged.

% REVTeX selects apsrev4-2 and writes its longbibliography control entry.
% BibTeX takes a database basename, without the .bib extension.
\bibliography{ref}

\end{document}